%% file: neurips_2026.tex
\documentclass{article}

\usepackage[main, preprint]{neurips_2026}

\usepackage[utf8]{inputenc} 
\usepackage[T1]{fontenc}    
\usepackage{hyperref}       
\usepackage{url}            
\usepackage{booktabs}       
\usepackage{amsfonts}       
\usepackage{nicefrac}       
\usepackage{microtype}      
\usepackage{xcolor}         
\usepackage{amsmath}
\usepackage{amsthm}
\usepackage{amssymb}
\usepackage{algorithm}
\usepackage{algpseudocode}

\usepackage{enumitem}
\usepackage{tcolorbox} 
\usepackage{wrapfig}
\usepackage{bbm}
\usepackage{mathtools}

\newtheorem{theorem}{Theorem}[section]
\newtheorem{proposition}[theorem]{Proposition}

\algtext*{EndFor}
\algtext*{EndIf}
\algtext*{EndFunction}

\title{Walking the Hypercube: Unbiased Quantum Partition Functions Without the Matrix}

\author{\textbf{Avinava Dubey}\thanks{Equal Contribution}\footnotemark[1]$^{*\color{purple}{\textbf{1}}}$ \quad Arijit Sehanobish\footnotemark[1]$^{*\color{purple}{\textbf{2}}}$\quad
\textbf{Krzysztof Choromanski}\footnotemark[1]$^{*\color{purple}{\textbf{3,4}}}$\vspace{0.3cm}\\ 
$^{\color{purple}{\textbf{1}}}$Google Research  $\ \ $
 $^{\color{purple}{\textbf{2}}}$Independent  $\ \ $  $^{\color{purple}{\textbf{3}}}$Google DeepMind  $\ \ $ $^{\color{purple}{\textbf{4}}}$Columbia University
}

\begin{document}

\maketitle

\begin{abstract}

Computing the partition function $\mathcal{Z} = \mathrm{tr}(e^{-\beta H})$ of a quantum spin Hamiltonian $H$ on $n$ sites is a fundamental problem in statistical physics and quantum chemistry. However exact evaluation requires $O(8^n)$ time and $O(4^n)$ memory making it intractable for all but the smallest systems. 
We propose an unbiased stochastic estimator of $\mathcal{Z}$,
and more generally of $\mathrm{tr}(f(H))$ for any function $f$ admitting a
convergent power series over exponentially large, implicitly defined operators using only local random walks, avoiding both matrix materialization and matrix-vector products. Our approach combines Graph Random Features with the Hutchinson's stochastic trace estimator, and exploits the algebraic structure of
quantum spin Hamiltonians to reduce the per-step computational cost to
$O(n + d)$, where $d$ is the mean degree of the spin coupling graph,
independent of the Hilbert space dimension $N = 2^n$. 
We validate the estimator
empirically against exact matrix exponentiation for small system sizes, and
demonstrate its applicability to system sizes where exact methods are
infeasible.

\end{abstract}
\input{intro}

\input{related_work}

\input{algorithms}

\input{experiments}

\input{conclusion}

\bibliographystyle{plain}
\bibliography{references}

\appendix

\input{appendix}

\end{document}

%% file: intro.tex
\section{Introduction}\label{sec:intro}

Computing traces of matrix functions of the form $\mathrm{tr}(f(H))$, where $H$
is a Hamiltonian matrix, is a central computational primitive across
statistical physics, quantum chemistry, and machine learning. In statistical
physics, the partition function $\mathcal{Z} = \mathrm{tr}(e^{-\beta H})$ at
inverse temperature $\beta > 0$ encodes all thermodynamic properties of a
quantum system. Similarly, in quantum chemistry, traces of resolvent operators yield
density of states estimates, while in machine learning, traces of matrix exponentials
appear in graph kernels \citep{choromanski2023taming} and Gaussian process
inference on graphs \citep{dunson2022graph}.

Although evaluating $\mathrm{tr}(f(H))$ is fundamental across various fields, computing it exactly is computationally intractable. 
For a quantum spin system on $n$ sites, $H$ acts on a
Hilbert space of dimension $N = 2^n$. Forming $H$ explicitly requires
$\mathcal{O}(4^n)$ memory, and computing $\mathrm{tr}(e^{-\beta H})$ via diagonalization
costs $\mathcal{O}(8^n)$ time. Even approximating the partition function of a classical
Ising model is \#P-hard in general \citep{jerrum1993polynomial}, and the quantum
case is no easier. Existing practical approaches such as quantum Monte Carlo
(QMC) methods \citep{sandvik1999stochastic}, tensor network
methods \citep{vidal2003efficient}, and stochastic Lanczos
quadrature \citep{ubaru2017fast} all require problem-specific
structure, introduce approximation errors, or scale poorly with
system size.

In this work, we propose a a fully local stochastic framework for estimating tr(f($H$)) where $H$ is defined implicitly over an exponential state space for a broad class of quantum spin Hamiltonians, without ever materializing the matrix or performing matrix-vector products. Our approach leads to a per-step computational cost
that is polynomial in $n$ and strictly independent of $N = 2^n$. While the total number of samples required may scale exponentially due to the fundamental \#P-hardness of the problem, our approach strictly decouples space complexity from time complexity. We reduce the memory footprint to $\mathcal{O}(n)$ and the per-step time to $\mathcal{O}(n+d)$. Our methodology combines
two existing tools: (1) Graph Random Features
(GRF) \citep{choromanski2023taming, reid2024general}, and (2) Hutchinson's stochastic trace
estimator \citep{hutchinson1990stochastic}. Unlike previous works on GRFs that require an explicit materialization of $H$, we bypass direct construction entirely by exploiting the specific
algebraic and graph-theoretic structure of each Hamiltonian class to reduce the
per-step cost as far as possible.

\paragraph{Setting and Models.} We consider Hamiltonians of the form $H = D + M$, where
$D$ is a diagonal operator encoding spin-spin interactions and $M$ is an
off-diagonal operator encoding a transverse field. The key structural property
we exploit is that $M$ induces a sparse, structured graph on the $N$-dimensional
configuration space $\{-1,+1\}^n$. For the models considered in this work, this corresponds to the $n$-dimensional
hypercube $Q_n$, where neighborhoods of any vertex
can be enumerated in $\mathcal{O}(n)$ time via bit operations, without storing the $N \times N$
matrix. The diagonal $D$ is maintained incrementally across walk steps at a cost of
$\mathcal{O}(d)$ per step, where $d$ is the mean degree of the coupling graph induced by
the spin-spin interaction matrix $J$. We develop and analyze our estimator for three Hamiltonian
classes of physical and theoretical interest:

\begin{enumerate}

    \item \textbf{Transverse Field Ising Model (TFIM).}
    $H = -\sum_{i<j} J_{ij} Z_i Z_j - \sum_i h_i X_i,$
    where $J_{ij}$ are pairwise spin couplings and $h_i > 0$ are transverse
    field strengths. This is the canonical model of quantum phase transitions
    \citep{sachdev2011quantum}. The off-diagonal part $M = -\sum_i h_i X_i$
    induces the hypercube graph $Q_n$ with edge weights $-h_i$. The coupling
    graph of $J$ has degree $d$, giving a per-step cost of $\mathcal{O}(n + d)$. For sparse
    couplings (e.g.\ 1D chain, 2D grid), $d = \mathcal{O}(1)$ and the cost reduces to
    $\mathcal{O}(n)$.

    \item \textbf{Sherrington-Kirkpatrick (SK) Model.}
    $H = -\sum_{i<j} J_{ij} Z_i Z_j - \sum_i h_i X_i,$
    where $J_{ij} \overset{\mathrm{i.i.d.}}{\sim} \mathcal{N}(0, J^2/n)$ are
    random couplings. This is the canonical spin glass model
    \citep{sherrington1975solvable}. The coupling graph is dense ($d = n-1$),
    so the incremental diagonal update costs $\mathcal{O}(n)$ per step, which is optimal
    since any spin flip necessarily changes all $n-1$ local fields.

    \item \textbf{XXZ Model.}
    $H = \sum_{i<j} J_{ij}(X_i X_j + Y_i Y_j) + \Delta \sum_{i<j} J_{ij} Z_i
    Z_j,$
    where $\Delta$ is an anisotropy parameter ($\Delta = 1$: Heisenberg model,
    $\Delta = 0$: XX model). The off-diagonal part $M$ now generates two-spin
    swap moves that preserve total magnetization, giving each configuration
    $\mathcal{O}(n^2)$ neighbors. The walk graph is no longer the hypercube but remains
    highly structured. The per-step cost is $\mathcal{O}(n^2)$ for neighbor generation and $\mathcal{O}(d_i +
    d_j)$ for the incremental diagonal update, where $i, j$ are the two flipped
    spins.

\end{enumerate}

\paragraph{Contributions.} Our main contribution is the following: For each of the above models and any function $f$
admitting a convergent power series $f(H) = \sum_{k=0}^\infty \alpha_k H^k$,
we construct an estimator $\hat{\mathcal{Z}}$ of $\mathcal{Z} = \mathrm{tr}(f(H))$ that guarantees the following:

\begin{itemize}
    \item \textbf{unbiasedness and sample complexity:} $\mathbb{E}[\hat{\mathcal{Z}}] =
    \mathrm{tr}(f(H))$, with absolutely no approximation of $H$ or $f$. The number of samples $M$ for $(\epsilon, \delta)$-accuracy scales as $\exp(O(\beta nd / \sqrt{1-p}))$, with no dependence on $N = 2^n$ (Theorem~\ref{thm:sample_complexity}). Empirically, the relative variance remains stable across system sizes at moderate temperatures.
    \item \textbf{Polynomial per-step cost:} Each random walk step costs $\mathcal{O}(n +
    d)$ for the TFIM and SK models.
    
    This cost has no dependence on $N =
    2^n$.
    \item \textbf{No matrix storage:} The $N \times N$ matrix $H$ is never
    explicitly formed. All quantities, including neighbors, edge weights, and diagonal energies, are
    computed on-the-fly from the $\mathcal{O}(n^2)$ parameter matrices $J$ and the $\mathcal{O}(n)$
    vector $h$.
    
    We demonstrate that HWE matches exact diagonalization to within a few percent for small $n$, scales to $n = 50$ ($2^{50} \approx 10^{15}$ dimensional Hilbert space) with ${\sim}620$\,MB memory, and produces unbiased estimates on frustrated systems where QMC fails. Since each Hutchinson sample is independent, the computation is embarrassingly parallel, achieving $25\times$ speedup on 32 workers.
    
\end{itemize}

The efficiency of our estimator stems from the observation that the graph structure of $H$, specifically the hypercube structure of
$M$ and the incremental update-ability of $D$ allows both the GRF walks and
the Hutchinson matrix-vector products to be executed dynamically without ever materializing
$H$. This approach successfully synthesizes GRF \citep{choromanski2023taming}, which provides an
unbiased estimator of any entry of $f(H)$ via random walks on the graph of $H$,
with Hutchinson's estimator \citep{hutchinson1990stochastic}, which converts matrix-vector products $f(H)z$ into a trace estimate via random Rademacher
vectors $z \in \{-1,+1\}^N$.

\paragraph{Organization.} Section~\ref{sec:general_framework} reviews the GRF and Hutchinson frameworks. Sections~\ref{sec:tfim},~\ref{sec:sk} and~\ref{sec:xxz} present the algorithm and
its per-step cost analysis for each model. Theorem~\ref{thm:unbiased} in Section~\ref{sec:general_framework} proves
exact unbiasedness. Section~\ref{sec:experiments} reports empirical comparisons
against exact computation via matrix exponentiation for small $n$, alongside several well-established baselines, and
demonstrates scaling behavior for large $n$ where exact methods are
infeasible.

%% file: related_work.tex
\section{Related Work}\label{sec:related_work}

\paragraph{Stochastic trace estimation.}
Estimating $\mathrm{tr}(A)$ without explicitly forming $A$ dates
back to the seminal work of Hutchinson \citep{hutchinson1990stochastic}, who introduced the estimator
$\mathrm{tr}(A) \approx \frac{1}{S}\sum_s z_s^\top A z_s$ for random vectors
$z_s$. \cite{avron2011randomized} provided the first rigorous sample complexity
bounds for several distributions $z$, showing that Rademacher vectors achieve
minimum variance while Gaussian vectors yield better concentration bounds. Moreover there has been several works~\citep{meyer2021hutch++, jiang2021optimal} that improve the Hutchinson's algorithm. Other extensions to Hutchinson's algorithm include matrix functions, where \cite{ubaru2017fast} combined Hutchinson's
estimator with the Lanczos algorithm and Gaussian quadrature to estimate
$\mathrm{tr}(f(A))$ for analytic $f$ and symmetric positive definite $A$, with
provable error bounds. \cite{han2017approximating} instead utilized stochastic Chebyshev approximations for the same problem. All these methods require
matrix-vector products with $A$, which in our setting imposes an intractable cost of $\mathcal{O}(N^2) = \mathcal{O}(4^n)$
per product if $H$ is formed explicitly. 
Our framework avoids this exponential overhead,
reducing the per-step cost to $\mathcal{O}(n + d)$ by exploiting the algebraic structure of the system directly.

\paragraph{Quantum Monte Carlo (QMC).}
QMC methods is an important baseline for simulating quantum spin systems at finite temperature.~\cite{sandvik1999stochastic} introduced the Stochastic Series Expansion (SSE) method, which represents the partition function $\mathcal{Z} =
\mathrm{tr}(e^{-\beta H})$ as a power series in $\beta H$ and samples the
resulting discrete configuration space via Markov chain Monte Carlo.

\paragraph{Tensor network methods.}
Tensor network approaches, primarily matrix product states (MPS) and the density
matrix renormalization group (DMRG), provide efficient representations of
quantum states for systems with limited entanglement \citep{white1992density, vidal2003efficient}. Estimating
$\mathrm{tr}(e^{-\beta H})$ via tensor networks typically involves imaginary-time
evolution, which inherently introduces Trotter errors by splitting $e^{-\beta H}$
into local factors. While computationally efficient for 1D systems, the cost scales exponentially in higher dimensions.

\paragraph{Kernel methods on graphs and Graph Random Features (GRF).}
Graph kernels based on matrix functions of the adjacency or Laplacian matrix,including the diffusion kernel \citep{kondor2002diffusion}, the $p$-step random
walk kernel, and the regularized Laplacian kernel are foundational to
graph classification and regression tasks in machine learning
\citep{vishwanathan2010graph}. Computing these kernels exactly requires $\mathcal{O}(N^3)$ operations. This has motivated scalable algorithms for the computation of the action of exponential of a matrix~\citep{al2011computing, bader2017improved, orecchia2012approximating, musco2018stability}. While these methods only work for the matrix exponentials, \cite{choromanski2023taming} introduced GRFs to construct unbiased estimators of certain graph kernels of the form $f(A)$ via random walks on the graph induced by $A$. The main insight is that the power series expansion
$f(A) = \sum_k \alpha_k A^k$ can be estimated entry-by-entry by sampling random walks of length $k$ with probability proportional to the absolute values of the edge weights, subsequently correcting for the sampling distribution via importance
weighting. The computational efficiency and attractive theoretical properties of GRFs have spurred extensive follow-up work optimizing the mechanism \citep{reid2023quasi, reid2024general, feinberg2024heating, choromanski2024optimal, choromanski2025computationally, zhang2025graph}. However, a limitation of these existing works on GRFs  requires \textit{explicit materialization and storage of the adjacency or Laplacian matrix}, which is computationally intractable for quantum systems.  To the best of our knowledge, this work represents the first application of GRFs to quantum Hamiltonians and our contribution can be interpreted as extending
graph kernel approximations to the exponentially large configuration space 
of a quantum spin system. Here, the graph structure of $H$, specifically the hypercube topology of the transverse field $M$ and the sparse coupling graph of $J$ enables
on-the-fly computation of all walk quantities at a cost of $\mathcal{O}(n + d)$ per step,
strictly independent of the Hilbert space dimension $N = 2^n$. This enables us to bypass the naive GRF algorithm which would be prohibitively expensive in this case.

\paragraph{Hardness of partition function computation.}
Exact computation of the partition function $\mathcal{Z} = \mathrm{tr}(e^{-\beta
H})$ is strictly \#P-hard in the general case.
\cite{jerrum1993polynomial} demonstrated that the partition function of
the classical ferromagnetic Ising model admits a fully polynomial randomized
approximation scheme (FPRAS), but the problem becomes \#P-hard when general (frustrated)
couplings are introduced. The quantum variant considered here is at least as computationally demanding
as the classical case: setting $h_i = 0$ for all $i$ reduces $H$ to the
classical Ising Hamiltonian $H = -\sum_{i<j} J_{ij} Z_i Z_j$, whose partition
function is exactly the classical Ising partition function. 
Our estimator does not circumvent these fundamental hardness results; rather, it isolates the exponential bottleneck entirely within the variance of the Monte Carlo sampling. Unlike exact methods that fail deterministically due to $\mathcal{O}(4^n)$ memory exhaustion, our framework trades intractable space complexity for sample complexity.

%% file: algorithms.tex
\section{Walking the Hypercube}
\label{sec:methodology}

Let $\mathcal{G} = (\mathcal{V}, \mathcal{E})$ denote a state-space graph on $N = 2^n$ vertices, where each vertex $x \in \{-1,+1\}^n$ corresponds to a spin configuration of an $n$-spin system in the computational basis. We investigate the thermodynamic properties of these systems by estimating the partition function trace at inverse temperature $\beta > 0$:
\begin{equation}~\label{eq:partition}
    \mathcal{Z} = \mathrm{tr}\bigl(e^{-\beta H}\bigr),
\end{equation}
where $H \in \mathbb{R}^{N \times N}$ is the system's Hamiltonian. Evaluating Eq.~\ref{eq:partition} is classically intractable for large $n$ due to the necessity of computing the matrix exponential of an exponentially large operator. 

In this section, we present a generalized zero-memory stochastic estimator for $\mathcal{Z}$ that bypasses this $\mathcal{O}(4^n)$ memory bottleneck. We first establish the framework combining Graph Random Features (GRFs) and Hutchinson's trace estimator (Section~\ref{sec:general_framework}). We then detail how this unified algorithm adapts dynamically to the specific graph-theoretic and algebraic structures of three distinct quantum systems without ever materializing the underlying matrices (Sections~\ref{sec:tfim} - \ref{sec:xxz}).

\subsection{Hypercube Walk Estimator (HWE)}\label{sec:general_framework}

To bypass explicitly forming $H$ or $e^{-\beta H}$, we leverage Graph Random Features (GRFs). Following \cite{choromanski2023taming, reid2024general}, we define the GRF mechanism below.

Let $H$ be a weighted graph (with possibly negative weights) with a set of vertices $\mathcal{V}$. Define $\mathcal{W}(v)$ as the distribution over random walks starting at vertex $v$, where at each step the walk moves from vertex $u$ to a neighbor $w$ with probability proportional to $|H_{uw}|$, and halts at each step independently with probability $p \in (0,1)$. 

To establish a rigorous theoretical guarantee on sample complexity, we first consider a \textit{Vanilla} walk variant. For a walk $\omega = (v_0, v_1, \dots, v_L)$ of length $L$, this variant drops a weight only at the final node:
\begin{equation}
\hat{\phi}_{\text{RR}}(\omega)_w = \frac{\alpha_L}{p(1-p)^L} \left( \prod_{s=0}^{L-1} \frac{H_{v_s v_{s+1}}}{t_{v_s v_{s+1}}} \right) \mathbb{I}[v_L = w]
\end{equation}
where $t_{uv} = |H_{uv}| / \sum_w |H_{uw}|$ is the transition probability. By eliminating mathematical cross-terms between steps, this formulation allows us to bound the estimator's variance:

\begin{theorem}[Sample Complexity]
To estimate $\mathcal{Z}$ within relative error $\epsilon$ with probability $1-\delta$, the Vanilla HWE requires $M = \mathcal{O}\left( \frac{1}{\epsilon^2 \delta} \exp\left( \mathcal{O}\left( \frac{\beta n d}{\sqrt{1-p}} \right) \right) \right)$ samples. (Proof in Appendix).
\label{thm:sample_complexity}
\end{theorem}

While theoretically tractable, discarding intermediate walk steps wastes valuable data and increases empirical variance. To maximize the signal extracted from every trajectory in practice, our implementation utilizes a \textit{Continuous Trail} walk. Instead of scoring only the final node, we define the continuous random feature vector by accumulating unbiased contributions at every step $\ell$:
\begin{equation}
\hat{\phi}(\omega)_w = \sum_{\ell=0}^L \alpha_\ell \frac{\prod_{s=0}^{\ell-1} H_{v_s v_{s+1}}}{\prod_{s=0}^{\ell-1} (1-p) \cdot t_{v_s v_{s+1}}} \mathbb{I}[v_\ell = w]
 \label{eq:rf_vector}
\end{equation}

The GRF estimator 
\begin{equation}
    \hat{\Phi}(v) = \frac{1}{R} \sum_{r=1}^R \hat{\phi}(\omega^{(r)}), \quad \omega^{(r)} \overset{\mathrm{i.i.d.}}{\sim} \mathcal{W}(v).
    \label{eq:grf_estimator}
\end{equation}
is provably unbiased for the $v$-th column of $g(H)$:

\begin{proposition}[Unbiasedness of GRF, \cite{choromanski2023taming}]
For any $v, w \in V$,
\begin{equation}
\mathbb{E}_{\mathcal{W}(v)}\left[\hat{\Phi}(v)_w\right] = [g(H)]_{vw}.
\end{equation}
\end{proposition}

We decompose $f(H) = g(H)^2$, where $g(H) = e^{-\frac{\beta}{2} H}$.
We fuse this decomposition with Hutchinson's stochastic trace estimator \cite{hutchinson1990stochastic}. Recall that for any symmetric matrix and a random vector $z \in \{-1,+1\}^N$ with i.i.d. Rademacher entries, $\mathbb{E}_z\bigl[z^\top A z\bigr] = \mathrm{tr}(A)$. By simulating two independent random walks $\omega^{(1)}$ and $\omega^{(2)}$ from $v$ to estimate $g(H)$, we define the Two-Walk GRF-Hutchinson estimator:
\begin{equation}
    \hat{\mathcal{Z}} = \frac{1}{S} \sum_{s=1}^S \sum_{v \in \mathcal{V}} \frac{1}{R} \sum_{r=1}^R \underbrace{\left( z^{(s)\top} \hat{\phi}(\omega^{(1, r)}) \right)}_{\text{Walk A Sum}} \underbrace{\left( z^{(s)\top} \hat{\phi}(\omega^{(2, r)}) \right)}_{\text{Walk B Sum}}.
    \label{eq:grf_hutch}
\end{equation}

Algorithm \ref{base_alg} outlines the procedural implementation of the HWE, operationalizing the Two-Walk GRF-Hutchinson estimator defined in Equation ~\ref{eq:grf_estimator}. To compute the partition function $\mathcal{Z} = \text{tr}(e^{-\beta H})$ without ever materializing the exponentially large Hamiltonian $H$, the algorithm exploits the decomposition $f(H) = g(H)^2$ alongside Hutchinson’s trace estimator. For a chosen number of samples $S$, independent Rademacher probe vectors $z^{(s)}$ are drawn. The algorithm then iterates over sampled root vertices $v \in \mathcal{V}$, simulating $R$ independent pairs of random walks ($\omega^{(1)}$ and $\omega^{(2)}$) from each vertex. The random features generated by these walks, $\hat{\phi}(\omega)$, act as unbiased estimators for the $v$-th column of $g(H) = e^{-\frac{\beta}{2}H}$. By projecting these feature vectors onto the probe vector $z^{(s)}$, we efficiently compute two independent scalar values (Walk A Sum and Walk B Sum). Accumulating the product of these paired sums and averaging across all walk pairs, root vertices, and probe vectors yields an unbiased, zero-memory stochastic estimate of the target trace $\hat{\mathcal{Z}}$.

\begin{theorem}[Unbiasedness of Two-Walk HWE]~\label{thm:unbiased}
    The estimator $\hat{\mathcal{Z}}$ satisfies $\mathbb{E}\bigl[\hat{\mathcal{Z}}\bigr] = \mathrm{tr}(f(H))$.
\end{theorem}
\begin{proof}
    By the tower property and independence of the walks and $z$: $\mathbb{E}\bigl[\hat{\mathcal{Z}}\bigr] = \sum_v \mathbb{E}_z \Bigl[ z^\top \mathbb{E}[\hat{\phi}^{(1)}] \mathbb{E}[\hat{\phi}^{(2)}]^\top z \Bigr]$. Since $\mathbb{E}[\hat{\phi}] = g(H)_{:v}$, this evaluates to $\sum_v \mathbb{E}_z \bigl[ z^\top g(H)_{:v} g(H)_{:v}^\top z \bigr]$. By Hutchinson's property, this is $\sum_v \langle g(H)_{:v}, g(H)_{:v} \rangle = \sum_v [g(H)^2]_{vv} = \mathrm{tr}(f(H))$.
\end{proof}

\begin{algorithm}[h]
\caption{Hypercube Walk Estimator (HWE)}
\label{base_alg}
\textbf{Objective:} Dynamic trace $\mathrm{tr}(f(H))$ estimation without the exponentially large Hamiltonian $H$.
\begin{algorithmic}[1]
    \State Draw $S$ independent probe vectors $z^{(s)} \sim \mathrm{Rad}(N)$.
    \For{sampled root states $v \in \mathcal{V}$}
        \For{walk pair $r = 1 \dots R$}
            \State \textbf{Walk A:} Simulate continuous walk $\omega^{(1)}$ from $v$.
            \State Compute Hutchinson Sum A: $P_1 = z^{(s)\top}\hat{\phi}(\omega^{(1)})$
            \State \textbf{Walk B:} Simulate continuous walk $\omega^{(2)}$ from $v$.
            \State Compute Hutchinson Sum B: $P_2 = z^{(s)\top}\hat{\phi}(\omega^{(2)})$
            \State Accumulate inner product: $\hat{Z}_v \gets \hat{Z}_v + (P_1 \times P_2)$
        \EndFor
    \EndFor
    \State \textbf{return} $\hat{\mathcal{Z}} = \frac{1}{S} \sum_{s=1}^S \sum_{v \in \mathcal{V}} \frac{\hat{Z}_v}{R}$ \Comment{Unbiased Trace Estimate}
\end{algorithmic}
\end{algorithm}

The resulting algorithm achieves a theoretical total complexity of $\mathcal{O}(M \cdot S \cdot R \cdot L \cdot n)$,  where $M$ is the number of sampled states.

\subsection{Adaptation for TFIM}\label{sec:tfim}

The TFIM Hamiltonian is:
\begin{equation}
    H_{\mathrm{TFIM}} = -\sum_{i < j} J_{ij} Z_i Z_j - \sum_{i=1}^n h_i X_i.
    \label{eq:tfim_main}
\end{equation}

Decomposing the Hamiltonian into $H = D + M$, the diagonal matrix $D$ captures the classical energy interactions, and the off-diagonal matrix $M = -\sum_i h_i X_i$ encodes the quantum fluctuations. 
The core mechanism relies on tracking the graph topology mathematically rather than storing it in memory. The off-diagonal support graph forms an $n$-dimensional hypercube where the $n$ neighbors of configuration $x$ are computable via bitwise flips ($\mathcal{O}(n)$ time). The diagonal energy $D_{xx} = -\sum_{i<j} J_{ij} x_i x_j$ is never recomputed from scratch. By maintaining a vector of local fields, the energy impact of a spin flip at index $i$ requires updating only the fields of its immediate neighbors. For sparse coupling matrices with mean degree $d$, this isolates the entire diagonal update strictly to $\mathcal{O}(d_i) = \mathcal{O}(1)$ operations. Precise implementation of HWE walk are defined in Algorithm~\ref{alg:tfim_nav}.

\begin{algorithm}[h]
\caption{TFIM Subroutines for HWE}
\label{alg:tfim_nav}
\textbf{Objective:} Execute HWE steps dynamically via $\mathcal{O}(n + d_i)$ state updates.
\begin{algorithmic}[1]
    \Function{InitWalk}{$v$} \Comment{Plugs into Alg. 1, Walk A, B}
        \State $x \gets v, \quad \ell_i \gets \sum_{j \in \mathcal{N}(i)} J_{ij} x_j \ (\forall i), \quad D_{xx} \gets -\frac{1}{2}\sum_i x_i \ell_i$
        \State \textbf{return} $x, \ell, D_{xx}$
    \EndFunction
    \Statex
    \Function{TakeStep}{$x, \ell, D_{xx}$} \Comment{Plugs into Alg. 1, Walk A, B}
        \State \textbf{Implicit Weights:} $H_{x, x \oplus e_i} \gets -h_i$, \quad $H_{xx} \gets D_{xx}$
        \State Transition $x \to x' = x \oplus e_i$ wp $\propto h_i$, or stay wp $\propto |D_{xx}|$
        \If{walk flipped spin $i$ to transition}
            \State $D_{x'x'} \gets D_{xx} + 2x_i \ell_i, \quad \ell_j \gets \ell_j - 2 J_{ij} x_i \ (\forall j \in \mathcal{N}(i)), \quad x_i \gets -x_i$
        \EndIf
        \State \textbf{return} $x, \ell, D_{x'x'}$
    \EndFunction
\end{algorithmic}
\end{algorithm}

\subsection{Adaptation for the SK Model}\label{sec:sk}

Beyond sparse lattices, the HWE scales to dense systems such as the Sherrington-Kirkpatrick (SK) spin glass model. The SK model features dense, all-to-all random couplings $J_{ij} \sim \mathcal{N}(0, J^2/n)$. Because every spin couples to every other spin, the physical coupling graph degree is $d = n-1$.
Despite this complete connectivity, the neighbor generation cost on the walk graph remains $\mathcal{O}(n)$, identical to the TFIM. The incremental diagonal update defined previously is bounded by $\mathcal{O}(n)$ per step. While every spin flip now necessarily alters all $n-1$ local fields, this $\mathcal{O}(n)$ update cost is mathematically optimal for dense coupling matrices and eliminates the $\mathcal{O}(n^2)$ overhead of naive energy recalculation. The precise $\mathcal{O}(n^2)$ initialization and $\mathcal{O}(n)$ dynamic updates are detailed in Algorithm~\ref{alg:sk_walk}.

\begin{algorithm}[h]
\caption{SK Model Subroutines for HWE}
\label{alg:sk_walk}
\textbf{Objective:} Execute HWE dynamically via $\mathcal{O}(n^2)$ init and $\mathcal{O}(n)$ dense updates.
\begin{algorithmic}[1]
    \Function{InitWalk}{$v$} \Comment{Plugs into Alg. 1, Walk A, B}
        \State $s \gets v, \quad \ell_i \gets \sum_{j \neq i} J_{ij} s_j \ (\forall i), \quad E \gets -\frac{1}{2}\sum_i s_i \ell_i$
        \State \textbf{return} $s, \ell, E$
    \EndFunction
    \Statex
    \Function{TakeStep}{$s, \ell, E$} \Comment{Plugs into Alg. 1, Walk A, B}
        \State \textbf{Implicit Weights:} $H_{s, s \oplus e_k} \gets -h_k$, \quad $H_{ss} \gets E$
        \State Transition $s \to s' = s \oplus e_k$ wp $\propto h_k$, or stay wp $\propto |E|$
        \If{walk flipped spin $k$ to transition}
            \State $E' \gets E + 2s_k \ell_k, \quad \ell_j \gets \ell_j - 2 J_{jk} s_k \ (\forall j \neq k), \quad s_k \gets -s_k$
        \EndIf
        \State \textbf{return} $s, \ell, E'$
    \EndFunction
\end{algorithmic}
\end{algorithm}

\subsection{Adaptation for the XXZ Model}\label{sec:xxz}

To demonstrate that our framework is \textit{not restricted to hypercube walk graphs}, we adapt the execution for the XXZ Hamiltonian. The XXZ model possesses a $U(1)$ symmetry that restricts transitions to specific constant-magnetization sectors of the Hilbert space. 
Under this physical constraint, the off-diagonal transition operator $M$ no longer generates single bit-flips, but rather two-spin swap moves ($01 \leftrightarrow 10$) that preserve total magnetization. Consequently, the walk graph is no longer an $n$-dimensional hypercube; instead, each configuration has $\mathcal{O}(n^2)$ valid neighbors. 

The dynamic execution is adapted as follows: neighbor generation scales to $\mathcal{O}(n^2)$ to enumerate all valid swaps, while the incremental local field maintenance scheme reduces the diagonal energy update to $\mathcal{O}(d_i + d_j)$ per transition, where $i$ and $j$ are the indices of the swapped spins. If the underlying coupling $J$ is structured (e.g., a nearest-neighbor lattice), $d_i+d_j = \mathcal{O}(1)$, allowing the walk to proceed independent of system size after an initial $\mathcal{O}(n^2)$ state calculation (see Appendix~\ref{app:algorithms} for exact implementation details).

%% file: experiments.tex
\section{Experiments}
\label{sec:experiments}

\begin{figure}[t]
    \centering
    \includegraphics[width=\linewidth]{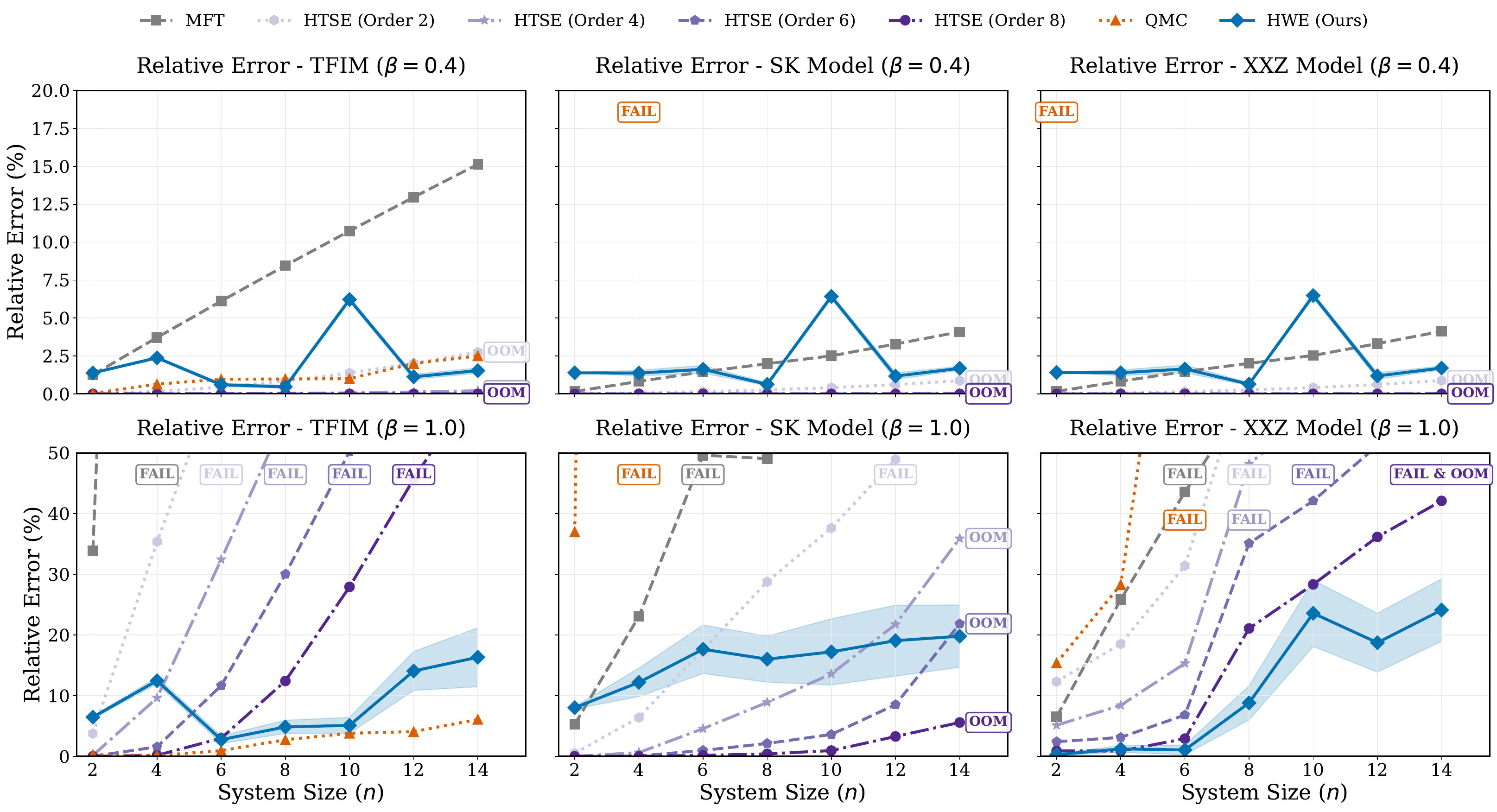}\vspace{-5mm}
    \caption{\small{\textbf{Relative Error across System Sizes.} A comparison of trace estimators on the TFIM, SK, and XXZ models at high ($\beta=0.4$, top) and low ($\beta=1.0$, bottom) temperatures. Methods exceeding a 40\% error threshold are strictly labeled as \textbf{FAIL}, while those exceeding available memory (32 GB) at $n=16$ are labeled \textbf{OOM}. At low temperatures, MFT fails to capture critical quantum fluctuations, QMC performs well for TFIM but poorly for rest of the evaluations, and HTSE mathematically diverge with increasing n even though they are the most accurate at smaller values of n. }}
    \label{fig:accuracy_grid} 
\end{figure}

Empirically, HWE maintains a bounded memory footprint and stable relative error across system sizes, avoiding the OOM failures and truncation errors of traditional methods.

\textbf{Experimental Baselines: }
We benchmark against five numerical methods:

\begin{itemize}[leftmargin=*]
    \item \textbf{Exact Diagonalization (ED):} Computes the full $2^n \times 2^n$ Hamiltonian matrix to solve $H|\psi_k\rangle = E_k|\psi_k\rangle$. The partition function is evaluated exactly as $\mathcal{Z}_{ED}(\beta) = \sum_{k=1}^{2^n} e^{-\beta E_k}$.
    
    \item \textbf{Mean-Field Theory (MFT):} Approximates the system by assuming each spin interacts with an average effective field. The partition function factorizes to $\mathcal{Z}_{MF}(\beta) = \prod_{i=1}^n 2 \cosh\left(\beta\sqrt{(\sum_j J_{ij}m_j)^2 + h_i^2}\right)$.

    \item \textbf{Quantum Monte Carlo (QMC):} Implemented via the Stochastic Series Expansion (SSE) variant. The mathematical formulation and mechanism are detailed in Section~\ref{sec:related_work}.
    
    \item \textbf{High-Temperature Series Expansions (HTSE):} Evaluates the partition function via a Taylor series of the matrix exponential: $\mathcal{Z}_{HTSE}(\beta) = \mathrm{tr}(I - \beta H + \frac{\beta^2}{2!}H^2 - \dots)$.
\end{itemize}

\begin{figure}[t]
    \centering
    \includegraphics[width=0.95\linewidth]{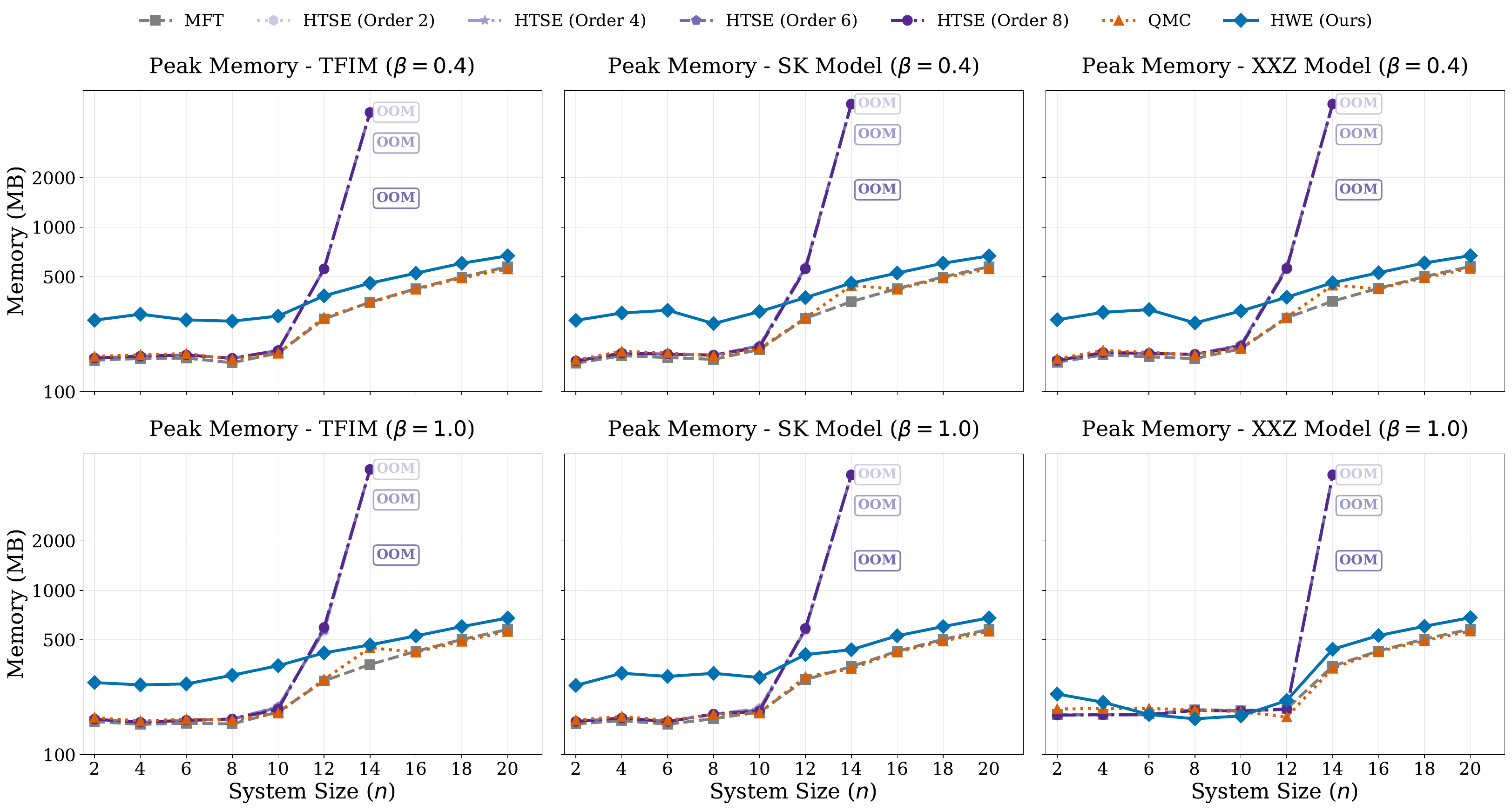}
    \caption{\small{\textbf{Peak Memory Scaling.} Memory footprint as a function of system size $n$. Exact matrix-based methods, including all orders of HTSE, exhibit an expected $O(4^n)$ memory explosion, triggering Out-Of-Memory (OOM, above 32 GB) failures strictly before $n=16$. In contrast, the GRF estimator computes random walks on-the-fly, entirely bypassing matrix materialization to maintain a bounded memory footprint across all evaluated models.}}
    \label{fig:memory_grid}
\end{figure}

\subsection{Standard TFIM}
The 1D chain TFIM serves as a sparse benchmark. With a nearest-neighbor coupling matrix $J$, generating neighbors costs $\mathcal{O}(n)$, and the diagonal energy update costs $\mathcal{O}(d_i)$ per step. Since $d_i = \mathcal{O}(1)$ for a 1D chain, HWE operates at $\mathcal{O}(n)$ per step. 
As Figure 1 shows, HTSE yield highly accurate estimates for small system sizes and higher temperatures (smaller $\beta$). However, the method's truncation error diverges as $n$ grows, a limitation that is compounded as the temperature is lowered ($\beta \to 1.0$). Furthermore, Figure 2 demonstrates that matrix-based methods, including HTSE, exhibit $\mathcal{O}(4^n)$ memory scaling, encountering out-of-memory (OOM) limits before $n=16$. In contrast, HWE bypasses matrix materialization entirely to maintain a bounded relative error. Memory usage stabilizes around 400-500 MB for larger $n$, making it straightforward to run simulations up to $n=20$ and beyond.

\subsection{Sherrington-Kirkpatrick Model}
The SK model provides a dense, frustrated benchmark, with a Hamiltonian featuring all-to-all random Gaussian couplings, $J_{ij} \sim \mathcal{N}(0, J^2/n)$. With a graph degree of $n-1$, HWE's incremental diagonal update scales to $\mathcal{O}(n)$ per step. 

MFT and QMC performs poorly at low temperatures (Figure 1). Similarly, while HTSE is accurate at high temperatures for small $n$, its error diverges sharply as $n$ increases and $\beta$ approaches $1.0$. HTSE (order 8) performs better than lower order HTSE methods as expected. Exact matrix methods are accurate for small $n$, but they hit OOM limits by $n=16$ (Figure 2, memory size of machine 32 GB). HWE yeilds relatively stable errors. As before the method gives the best tradeoff of memory used and accuracy. Consistent with the TFIM results, peak memory remains around 400-500 MB for larger $n$, allowing the method to scale to $n=20$.

\subsection{XXZ Model}
We benchmark the XXZ Hamiltonian at the Heisenberg point ($\Delta = 1.0$) with uniform coupling $J = 0.2$ on a random sparse graph at inverse temperature $\beta = 1.0$. This low temperature amplifies higher-order quantum fluctuations, and the model's $U(1)$ symmetry restricts valid dynamics to constant-magnetization sectors.

As Figure 1 shows, the random graph topology induces frustration, causing QMC to fail. Although HTSE provides good approximations at higher temperatures, the target low-temperature regime ($\beta=1.0$) severely degrades its accuracy. Meanwhile, exact matrix formation reaches memory limits before $n=16$ (Figure 2). HWE addresses the symmetry constraint through a magnetization-preserving walk, dynamically generating the $\mathcal{O}(n^2)$ valid two-spin swap transitions rather than explicitly forming the constrained Hilbert space matrix. This yields an unbiased trace estimate while maintaining a consistent memory footprint, scaling to $n=20$ and requiring roughly 400 MB.

\begin{figure}[h]
    \centering
    \includegraphics[width=0.95\linewidth]{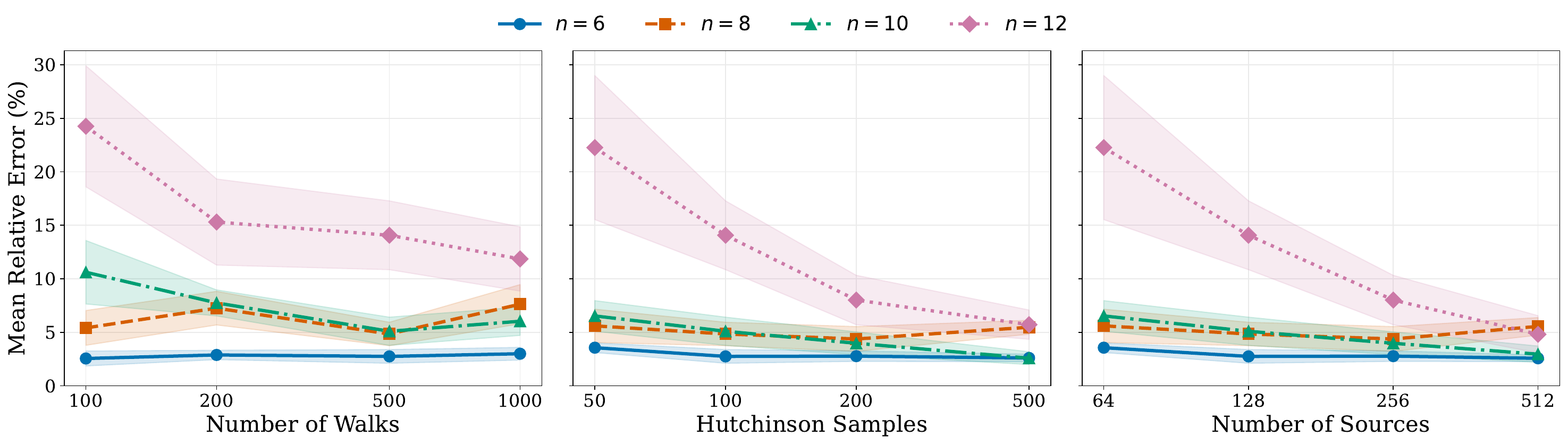}\vspace{-3mm}
    \caption{Hyperparameter ablation for HWE. Mean relative error and variance (shaded) decrease monotonically with respect to the number of walks, Hutchinson probes, and source nodes across varying system sizes.}
  \label{fig:ablation}\vspace{-3mm}
\end{figure}

\subsection{Ablation Study}

We evaluate the sensitivity of the HWE to its three core sampling hyperparameters: the number of random walks ($R$), Hutchinson probe vectors ($S$), and sampled source nodes ($M$). Figure~\ref{fig:ablation} reports the mean relative error and estimator variance across these dimensions for varying system sizes ($n \in \{6, 8, 10, 12\}$). As expected for a Monte Carlo method, increasing the sample count across any axis monotonically decreases both error and variance. This convergence behavior can be seen across system sizes, confirming that HWE's precision can be tuned independently of the state space dimension $N$ via trivially parallelizable sampling.

\begin{figure}[t]
    \centering
    \includegraphics[width=\linewidth]{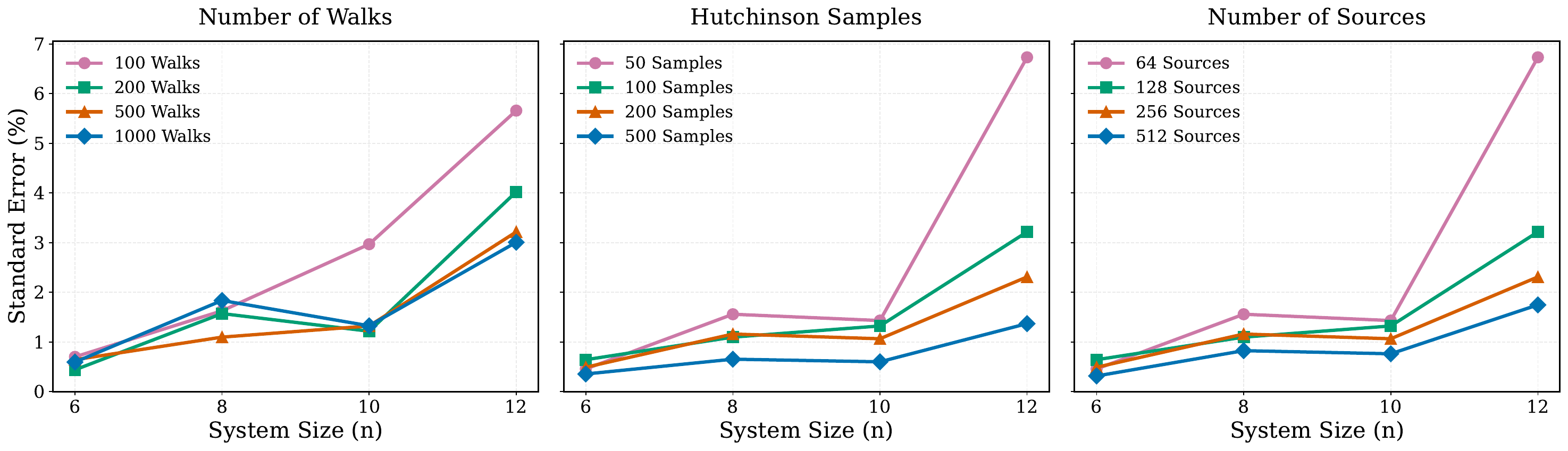}
    \caption{Standard Error scaling of the HWE estimator as a function of system size ($n$) across varying numbers of Walks, Hutchinson Samples, and Source Nodes.}
  \label{fig:se}
\end{figure}

\textbf{Variance Scaling: }
Figure \ref{fig:se} illustrates the scaling of the estimator's variance with the size of the system $n$. Consistent with our understanding, the baseline standard error grows due to the problem's underlying \#P-hardness. However, increasing the Monte Carlo hyperparameters monotonically suppresses this noise. Because HWE avoids explicit matrix materialization and maintains a $\mathcal{O}(n+d)$ per-step cost, executing the extensive parallel sampling required to bound this variance remains computationally tractable.

\subsection{Computation Time}

\begin{wrapfigure}{R}{0.6\textwidth}
  \vspace{-15pt}
  \centering
  \includegraphics[width=\linewidth]{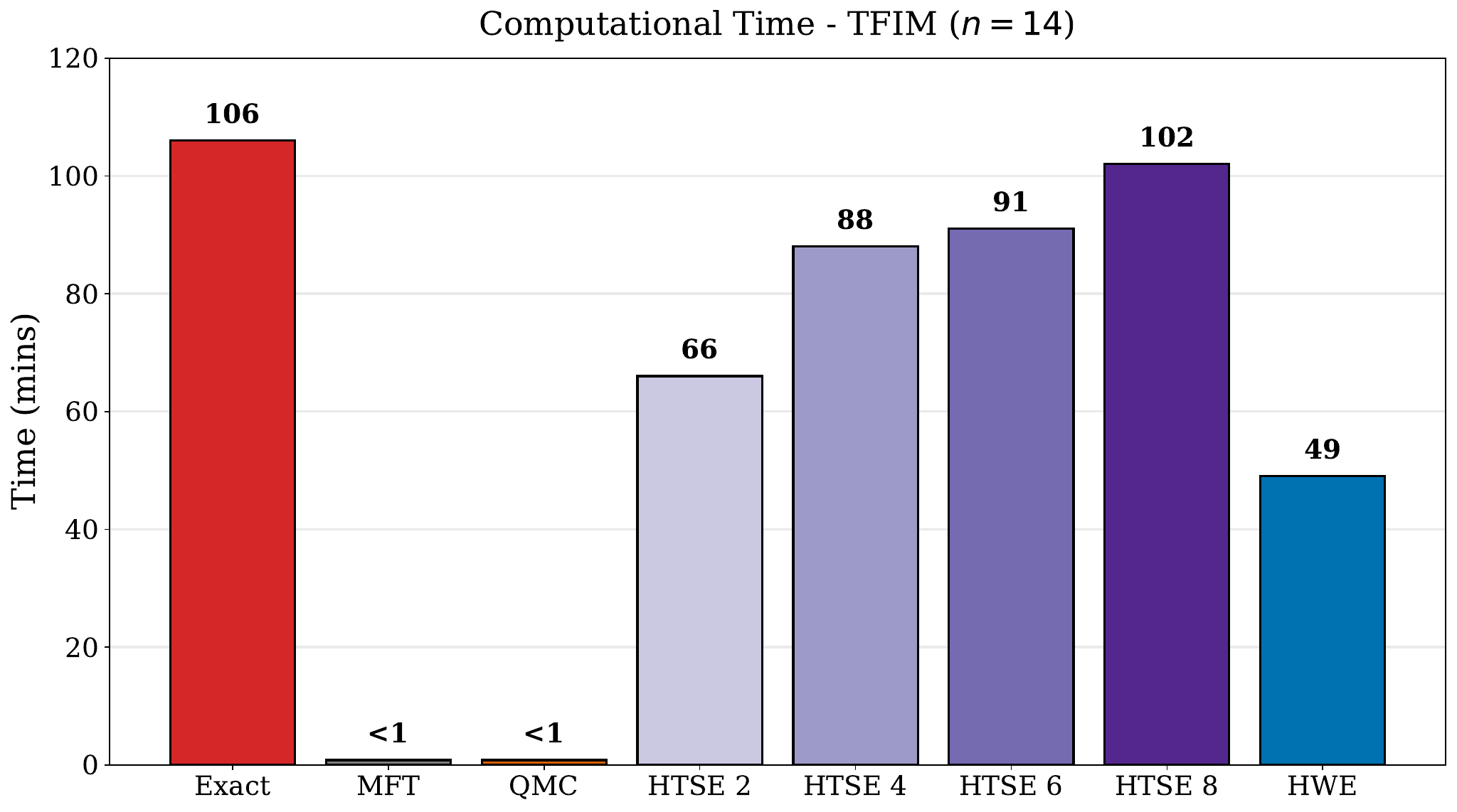}\vspace{-4mm}
  \caption{Wall-clock computation time.}
  \label{fig:time}
  \vspace{-5pt}
\end{wrapfigure}
Figure~\ref{fig:time} compares the wall-clock execution time for evaluating the TFIM partition function at $n=14$. ED requires 106 minutes to evaluate the trace. Similarly, the dense matrix multiplications required for HTSE impose substantial computational overhead, resulting in execution times scaling from 66 to 102 minutes as the Taylor expansion order increases. By operating exclusively on dynamically generated local graph transitions and avoiding explicit matrix-vector products, HWE completes the estimation in 49 minutes. While MFT and QMC execute in under one minute, they have some of the worst error (Figure~\ref{fig:accuracy_grid}).

\subsection{Scalability and Parallelization}\label{sec:scalability}

Because calculating the partition function for general frustrated Hamiltonians is \#P-hard, exact methods inevitably fail due to an $\mathcal{O}(4^n)$ continuous memory limit. HWE relocates this exponential bottleneck from an insurmountable memory barrier to an embarrassingly parallelizable time bottleneck. 

\textbf{Parallel Speedup:} Since each Hutchinson sample is strictly independent, the algorithm achieves near-linear scaling with standard parallel compute. Table \ref{tab:parallel} demonstrates scaling on a TFIM system ($n=14$), achieving a $25.1\times$ relative speedup on 32 workers, reducing execution from over 15 minutes to under 2 minutes with no degradation in estimator stability.

\begin{table}[h]
\centering
\caption{Parallel Speedup for TFIM ($n=14$).}
\label{tab:parallel}
\begin{tabular}{cccc}
\toprule
Workers & Relative Speedup & Rel. Diff in $\hat{\mathcal{Z}}$ & $\mathrm{Var}(\hat{\mathcal{Z}})/\hat{\mathcal{Z}}^2$ \\
\midrule
1  & $1.00\times$ & --- & $7 \times 10^{-6}$ \\
4  & $3.62\times$ & -0.98\% & $1.5 \times 10^{-5}$ \\
8  & $7.78\times$ & +1.90\% & $1.5 \times 10^{-5}$ \\
16 & $13.72\times$ & -0.16\% & $1.5 \times 10^{-5}$ \\
32 & $25.12\times$ & -0.16\% & $1.5 \times 10^{-5}$ \\
\bottomrule
\end{tabular}
\end{table}

\textbf{Large-$n$ Validation:} By eliminating the memory barrier, HWE can scale to systems completely unreachable by exact diagonalization. Table \ref{tab:large_n} shows HWE successfully evaluating a TFIM system up to $n=50$ (a $2^{50} \approx 10^{15}$ dimensional Hilbert space) using 64 cores. The peak memory remained strictly bounded to $\approx 620$ MB. 

\begin{table}[h]
\centering
\caption{Large-$n$ Scaling for TFIM ($\beta=0.4$, 64 workers).}
\label{tab:large_n}
\begin{tabular}{cccc}
\toprule
$n$ & $\mathrm{Var}(\hat{\mathcal{Z}})/\hat{\mathcal{Z}}^2$ & Avg Wall Time & Peak Memory \\
\midrule
20 & $2.0 \times 10^{-5}$ & 371.5s & 625.4 MB \\
30 & $4.8 \times 10^{-5}$ & 467.8s & 623.1 MB \\
40 & $2.7 \times 10^{-4}$ & 483.3s & 623.3 MB \\
50 & $5.8 \times 10^{-3}$ & 508.8s & 620.7 MB \\
\bottomrule
\end{tabular}
\end{table}

To validate accuracy at these massive scales, we utilized two approaches. First, we isolated the off-diagonal transverse field machinery (the $\mathcal{M}$-only estimator, $\hat{\mathcal{Z}}_M = \mathrm{tr}(e^{-\beta M})$), which yielded a stable relative error of 6.79\% at $n=50$. Second, for the full TFIM model, we used the Jordan-Wigner (JW) transformation (which solves 1D unfrustrated chains in $\mathcal{O}(n^3)$ time) as an oracle. Evaluated against JW at $\beta=0.4$, the GRF estimator's average error scaled gracefully, increasing from 2.5\% at $n=14$ to just 10.25\% at $n=20$.

\subsection{The Sign Problem and Variance Scaling}\label{sec:sign_problem}

For frustrated quantum systems, stochastic estimators inevitably encounter the sign problem at low temperatures, where rapid sign alterations in the walk paths cause the variance to explode. We quantify this via the effective sign metric $\langle \mathrm{sign} \rangle = \bar{\mathcal{Z}}[\mathrm{signed}]/\bar{\mathcal{Z}}[\mathrm{unsigned}]$. Note that unlike standard Quantum Monte Carlo (QMC), GRF estimates are products of two walk sums containing independent Taylor and Rademacher signs, meaning $\langle \mathrm{sign} \rangle$ can occasionally exceed 1 when constructive interference occurs.

As shown in Table \ref{tab:sign_variance}, the effective sign decays severely at higher $\beta$ (low temperatures), driving an exponential increase in relative variance. However, at moderate temperatures ($\beta \le 0.5$), the effective sign decays gracefully. 

Crucially, while the relative variance $\mathrm{Var}(\hat{\mathcal{Z}})/\hat{\mathcal{Z}}^2$ is highly sensitive to temperature, it exhibits remarkable stability across scaling system sizes $n$. At $\beta=0.4$, the relative variance for the frustrated TFIM remains virtually flat from $n=4$ ($1.0 \times 10^{-4}$) to $n=20$ ($1.8 \times 10^{-5}$).

\begin{table}[h]
\centering
\caption{Effective Sign and Relative Variance scaling across inverse temperature $\beta$ (at $n=10$) and system size $n$ (at $\beta=0.4$).}
\label{tab:sign_variance}
\begin{tabular}{ccccccc}
\toprule
& \multicolumn{2}{c}{Frustrated TFIM} & & \multicolumn{2}{c}{XXZ Model} \\
\cmidrule{2-3} \cmidrule{5-6}
$\beta$ ($n=10$) & Eff. Sign & $\mathrm{Var}/\hat{\mathcal{Z}}^2$ & & Eff. Sign & $\mathrm{Var}/\hat{\mathcal{Z}}^2$ \\
\midrule
0.1 & 0.837 & $1.4 \times 10^{-6}$ & & 0.839 & $1.6 \times 10^{-6}$ \\
0.5 & 0.561 & $3.4 \times 10^{-4}$ & & 0.729 & $1.8 \times 10^{-4}$ \\
1.0 & 0.508 & $1.3 \times 10^{-2}$ & & 0.542 & $0.02$ \\
2.0 & 0.620 & $21.5$ & & 0.048 & $64.6$ \\
\midrule
$n$ ($\beta=0.4$) & Eff. Sign & $\mathrm{Var}/\hat{\mathcal{Z}}^2$ & & Eff. Sign & $\mathrm{Var}/\hat{\mathcal{Z}}^2$ \\
\midrule
6  & 0.775 & $1.9 \times 10^{-4}$ & & 0.770 & $9.9 \times 10^{-5}$ \\
10 & 0.725 & $7.5 \times 10^{-6}$ & & 0.746 & $7.8 \times 10^{-5}$ \\
14 & 0.693 & $8.6 \times 10^{-6}$ & & 1.080 & $2.9 \times 10^{-4}$ \\
20 & 0.658 & $1.8 \times 10^{-5}$ & & 0.625 & $4.8 \times 10^{-4}$ \\
\bottomrule
\end{tabular}
\end{table}

%% file: conclusion.tex
\section{Conclusion}

We introduced HWE, an unbiased $\mathcal{O}(n + d)$ per-step estimator for $\mathrm{tr}(f(H))$ across quantum spin Hamiltonians. By leveraging Graph Random Features and incremental local updates, HWE bypasses explicit matrix formation, matrix-vector products, and Trotter approximations. This provides a strictly unbiased, memory-efficient framework capable of scaling to Hilbert space dimensions where exact matrix methods fail.

%% file: appendix.tex
\section {Proof Theorem \ref{thm:sample_complexity}}
\begin{proof}
Let $\hat{Z}_v = \langle \hat{\phi}^{(1)}, \hat{\phi}^{(2)} \rangle$ be the single-node unbiased trace estimator derived from two statistically independent random walks, such that $\mathbb{E}[\hat{Z}_v] = [f(H)]_{vv}$. Our goal is to bound the sample complexity $M$ required to estimate the total partition function $\mathcal{Z}$ within a relative error $\epsilon$ with probability $1-\delta$.

We first bound the variance of the estimator, which is strictly upper-bounded by its second moment: $\mathrm{Var}(\hat{Z}_v) \le \mathbb{E}[\hat{Z}_v^2]$. Applying the Cauchy-Schwarz inequality and leveraging the statistical independence of the two walks, we obtain:
\begin{equation}
    \mathbb{E}[\hat{Z}_v^2] = \mathbb{E}\left[ \langle \hat{\phi}^{(1)}, \hat{\phi}^{(2)} \rangle^2 \right] \le \mathbb{E}\left[ \|\hat{\phi}^{(1)}\|_2^2 \|\hat{\phi}^{(2)}\|_2^2 \right] = \left( \mathbb{E}\left[ \|\hat{\phi}\|_2^2 \right] \right)^2.
\end{equation}
To eliminate cross-terms, we utilize the Vanilla estimator variant, which terminates and drops a single weight at a randomized length $L$ drawn from a geometric distribution with halting probability $p$. The feature vector is strictly one-hot, yielding a squared $L_2$ norm of:
\begin{equation}
    \|\hat{\phi}\|_2^2 = \frac{\alpha_L^2}{p^2(1-p)^{2L}} \left( \prod_{s=0}^{L-1} \frac{H_{v_s v_{s+1}}}{t_{v_s v_{s+1}}} \right)^2.
\end{equation}
By definition of the transition probabilities $t_{uv} = |H_{uv}| / \|H_{u:}\|_1$, the edge weight fractions boundedly reduce to the absolute row sum of the current node: $|H_{uv}|/t_{uv} = \|H_{u:}\|_1 \le W_{\max}$, where $W_{\max}$ is the maximum absolute row sum of the matrix. Consequently, for a fixed length $L$, the squared norm is bounded by $\|\hat{\phi}\|_2^2 \le \frac{\alpha_L^2}{p^2(1-p)^{2L}} W_{\max}^{2L}$.

Taking the expectation over all possible walk lengths $\ell \sim \mathrm{Geom}(p)$ and substituting the Taylor coefficients $\alpha_\ell = \frac{(-\beta/2)^\ell}{\ell!}$, we have:
\begin{equation}
    \mathbb{E}\left[ \|\hat{\phi}\|_2^2 \right] \le \sum_{\ell=0}^\infty p(1-p)^\ell \frac{\alpha_\ell^2}{p^2(1-p)^{2\ell}} W_{\max}^{2\ell} = \frac{1}{p} \sum_{\ell=0}^\infty \frac{1}{(\ell!)^2} \left( \frac{\beta W_{\max}}{2\sqrt{1-p}} \right)^{2\ell}.
\end{equation}
We recognize this infinite series as the exact Taylor expansion of the Modified Bessel Function of the First Kind, $I_0(z) = \sum_{\ell=0}^\infty \frac{1}{(\ell!)^2} (z/2)^{2\ell}$, evaluated at $z = \frac{\beta W_{\max}}{\sqrt{1-p}}$. It is a well-established property that $I_0(z)$ grows asymptotically as $I_0(z) \sim \frac{e^z}{\sqrt{2\pi z}}$. Absorbing static constants into the asymptotic notation, the expected squared length is strictly bounded by exponential growth:
\begin{equation}
    \mathbb{E}\left[ \|\hat{\phi}\|_2^2 \right] \le \mathcal{O}\left( \exp\left( \frac{\beta W_{\max}}{\sqrt{1-p}} \right) \right) \implies \mathrm{Var}(\hat{Z}_v) \le \mathcal{O}\left( \exp\left( \frac{2\beta W_{\max}}{\sqrt{1-p}} \right) \right).
\end{equation}

To estimate the full trace over the $N \times N$ matrix, we average $M$ independent node estimates and scale by $N$. Thus, the total process variance is bounded by $\frac{N^2}{M} \mathcal{O}\left( \exp\left( \frac{2\beta W_{\max}}{\sqrt{1-p}} \right) \right)$.

By Chebyshev's Inequality, to guarantee $\mathbb{P}(|\hat{\mathcal{Z}} - \mathcal{Z}| \ge \epsilon \mathcal{Z}) \le \delta$, we require a sample size $M$ satisfying:
\begin{equation}
    M = \mathcal{O}\left( \frac{\mathrm{Var}(N\hat{Z}_v)}{\epsilon^2 \delta \mathcal{Z}^2} \right).
\end{equation}
To evaluate the denominator, we require a strict lower bound on the true target $\mathcal{Z} = \sum_{i=1}^N e^{-\beta E_i}$, where $E_i$ are the energy eigenvalues of $H$. By the Gershgorin Circle Theorem, the maximum possible eigenvalue is strictly bounded by the maximum row sum: $E_i \le W_{\max}$. Substituting this yields a conservative minimum state contribution, giving a total partition lower bound of $\mathcal{Z} \ge N e^{-\beta W_{\max}}$.

Substituting the numerator and denominator into the Chebyshev bound yields:
\begin{equation}
    M = \mathcal{O}\left( \frac{N^2 \exp\left( \frac{2\beta W_{\max}}{\sqrt{1-p}} \right)}{\epsilon^2 \delta \cdot N^2 \exp(-2\beta W_{\max})} \right) = \mathcal{O}\left( \frac{1}{\epsilon^2 \delta} \exp\left( 2\beta W_{\max} \left( 1 + \frac{1}{\sqrt{1-p}} \right) \right) \right).
\end{equation}
Crucially, the exponential spatial dimension $N^2$ perfectly cancels out. Finally, for a quantum spin Hamiltonian on $n$ sites with a maximum local coupling degree $d$, the maximum row sum is bounded by $W_{\max} = \mathcal{O}(nd)$. Absorbing scalar multipliers into the asymptotic formulation yields the final dimensionality-free sample complexity bound:
\begin{equation}
    M = \mathcal{O}\left( \frac{1}{\epsilon^2 \delta} \exp\left( \mathcal{O}\left( \frac{\beta nd}{\sqrt{1-p}} \right) \right) \right).
\end{equation}
\end{proof}

\section{Detailed Algorithms \label{app:algorithms}}

\begin{algorithm}[ht]
\caption{Unbiased Trace Estimation via Dual GRF Walks}
\label{alg:grf_dual_walk}
\begin{algorithmic}[1]
\Require Coefficients $f(k)$ for the expansion of $\sqrt{f(H)}$, halt probability $p_{\text{halt}} \in (0, 1)$, number of Hutchinson samples $N_{\text{Hutch}}$, number of source nodes $N_{\text{sources}}$, number of walk pairs per source $N_{\text{walks}}$, dimension $N = 2^n$
\Ensure Unbiased estimate of $\text{Tr}(f(H))$
\State $\text{norm} \gets \frac{N}{N_{\text{sources}} \times N_{\text{walks}}}$
\State $E_{\text{samples}} \gets [\,]$
\For{$s = 1, \dots, N_{\text{Hutch}}$}
    \State $E_{\text{hutch}} \gets 0$
    \For{$m = 1, \dots, N_{\text{sources}}$}
        \State Sample start node $v \sim \text{Uniform}(0, N-1)$
        \For{$w = 1, \dots, N_{\text{walks}}$}
            \State \Comment{Generate two independent estimates for the same source $v$}
            \State $\text{sum}_A \gets \textsc{SampleWalk}(v, s, f, p_{\text{halt}})$ \Comment{See Procedure below}
            \State $\text{sum}_B \gets \textsc{SampleWalk}(v, s, f, p_{\text{halt}})$
            \State $E_{\text{hutch}} \gets E_{\text{hutch}} + \text{norm} \times (\text{sum}_A \times \text{sum}_B)$
        \EndFor
    \EndFor
    \State Append $E_{\text{hutch}}$ to $E_{\text{samples}}$
\EndFor
\State \Return $\text{mean}(E_{\text{samples}})$

\Statex
\Procedure{SampleWalk}{$v, s, f, p_{\text{halt}}$}
    \State $x \gets v, \quad W_{\text{prod}} \gets 1.0, \quad P_{\text{marg}} \gets 1.0, \quad k \gets 0, \quad \text{acc} \gets 0$
    \State $\sigma, D, l \gets \textsc{InitDiagonalState}(x)$
    \Loop
        \State $\mathcal{N}_{\text{off}}, \mathcal{W}_{\text{off}} \gets \textsc{GetNeighborsAndWeights}(x)$
        \State $\mathcal{N} \gets [x] \cup \mathcal{N}_{\text{off}}, \quad \mathcal{W} \gets [D] \cup \mathcal{W}_{\text{off}}$
        \State $P \gets |\mathcal{W}| / \sum |\mathcal{W}|$
        \State \Comment{Accumulate contribution weighted by Rademacher variable $z^{(s)}_x$}
        \State $\text{acc} \gets \text{acc} + z^{(s)}_x \times \frac{W_{\text{prod}}}{P_{\text{marg}}} \times f(k)$
        \State Draw $u \sim \text{Uniform}(0, 1)$
        \If{$u < p_{\text{halt}}$ \textbf{or} $\mathcal{N}$ is empty} \textbf{break} loop \EndIf
        \State Sample index $idx$ from distribution $P$ and update $x_{\text{next}} \gets \mathcal{N}[idx]$
        \State $W_{\text{prod}} \gets W_{\text{prod}} \times \mathcal{W}[idx]$
        \State $P_{\text{marg}} \gets P_{\text{marg}} \times (1 - p_{\text{halt}}) \times P[idx]$
        \If{$x_{\text{next}} \neq x$}
            \State $c \gets \log_2(x \oplus x_{\text{next}})$
            \State $\sigma, D, l \gets \textsc{FlipSpinIncremental}(c, \sigma, D, l)$
        \EndIf
        \State $x \gets x_{\text{next}}, \quad k \gets k + 1$
    \EndLoop
    \State \Return acc
\EndProcedure
\end{algorithmic}
\end{algorithm}

\begin{algorithm}[ht]
\caption{TFIM Subroutines (Incremental State Updates)}
\label{alg:tfim_subroutines}
\begin{algorithmic}[1]
\Require System size $n$, transverse fields $h \in \mathbb{R}^n$, coupling adjacency list $adj$

\vspace{2mm}
\Function{GetNeighborsAndWeights}{$x$}
    \State $\mathcal{N}_{\text{off}} \gets []$, $\mathcal{W}_{\text{off}} \gets []$
    \For{$i = 0, \dots, n-1$}
        \State Append $(x \oplus 2^i)$ to $\mathcal{N}_{\text{off}}$
        \State Append $-h_i$ to $\mathcal{W}_{\text{off}}$
    \EndFor
    \State \Return $\mathcal{N}_{\text{off}}, \mathcal{W}_{\text{off}}$
\EndFunction

\vspace{2mm}
\Function{InitDiagonalState}{$x$}
    \State Initialize local fields $l \gets \vec{0} \in \mathbb{R}^n$
    \For{$i = 0, \dots, n-1$}
        \State $\sigma_i \gets 1 - 2 \times ((x \gg i) \mathbin{\&} 1)$
    \EndFor
    \For{$i = 0, \dots, n-1$}
        \For{$(j, J_{ij}) \in adj[i]$}
            \State $l_i \gets l_i + J_{ij} \sigma_j$
        \EndFor
    \EndFor
    \State $D \gets -0.5 \sum_{i=0}^{n-1} \sigma_i l_i$ \Comment{Compute initial diagonal entry}
    \State \Return $\sigma, D, l$
\EndFunction

\vspace{2mm}
\Function{FlipSpinIncremental}{$i, \sigma, D, l$}
    \State $D \gets D + 2.0 \times \sigma_i \times l_i$
    \For{$(j, J_{ij}) \in adj[i]$}
        \State $l_j \gets l_j - 2.0 \times J_{ij} \times \sigma_i$
    \EndFor
    \State $\sigma_i \gets -\sigma_i$
    \State \Return $\sigma, D, l$
\EndFunction

\end{algorithmic}
\end{algorithm}

We also provide the detailed algorithm for the Random Ising Model (Sherrington-Kirkpatrick model).

\section{Spin Glass Systems}
\label{app:spin_glasses}
In this section we will provide the algorithm to compute the neighbors on the fly for a dense random Ising system. 

Algorithm~\ref{alg:sk_walk} presents an $O(n)$ incremental update scheme for traversing the configuration space of the Sherrington-Kirkpatrick (SK) model. In dense spin systems with all-to-all connectivity, naive energy evaluations require $O(n^2)$ operations per transition. We circumvent this bottleneck by maintaining a vector of local fields, 
$l_i = \sum_{j \neq i} J_{ij}s_j$, which serves as a sufficient statistic for the local energy gradient. Upon a single spin-flip at index $k$, the Hamiltonian shift 
$\Delta E$ is computed in constant time, while the global field consistency is restored in $O(n)$ time. This linear scaling is critical for simulating long-time trajectories and high-resolution exploration of the complex, non-convex landscapes characteristic of mean-field spin glasses.

\begin{algorithm}[t]
\caption{On-the-Fly Navigation in Dense SK Spin System}
\label{alg:sk_walk_extended}
\begin{algorithmic}[1]
\Require Number of spins $n$, couplings $J \in \mathbb{R}^{n \times n}$, field $h \in \mathbb{R}^n$, initial state $x \in \{0,1\}^n$
\Ensure Sequence of visited states and energies

\State Convert $x$ to spin vector $s \in \{-1,+1\}^n$ via $s_i \leftarrow 1 - 2 x_i$
\State Initialize local fields:
\[
\ell_i \leftarrow \sum_{j \neq i} J_{ij} s_j \quad \forall i
\]
\State Compute initial energy:
\[
E \leftarrow -\frac{1}{2} \sum_{i} s_i \ell_i
\]

\For{each step $t = 1,2,\dots$}
    \State Select spin index $k \in \{1,\dots,n\}$
    
    \State \textbf{(Neighbor generation)}
    \State Flip spin: $s_k \leftarrow -s_k$
    
    \State \textbf{(Incremental energy update)}
    \State $\Delta E \leftarrow 2 s_k \ell_k$
    \State $E \leftarrow E + \Delta E$
    
    \State \textbf{(Update local fields in $O(n)$)}
    \For{each $j \neq k$}
        \State $\ell_j \leftarrow \ell_j - 2 J_{jk} s_k$
    \EndFor
    \State $\ell_k \leftarrow -\ell_k$
    
    \State Record $(x, E)$
\EndFor
\end{algorithmic}
\end{algorithm}

\section{XXZ System}

In this section, we provide a detailed description of our novel random walk mechanism for the XXZ system, structured as a magnetization-preserving incremental Markov chain. Unlike standard Ising-type dynamics, the XXZ Hamiltonian $\mathcal{H}$ possesses a $U(1)$ symmetry that restricts its action to specific constant-magnetization sectors $\Omega_m$ of the Hilbert space. Our algorithm explicitly respects this physical constraint by utilizing $01 \leftrightarrow 10$ swap moves as its primary transition operators. To ensure scalability to large spin systems, we implement an incremental local field maintenance scheme, which reduces the computational complexity of the diagonal energy updates to $O(d_i + d_j)$ per transition, where $d$ denotes the vertex degree in the coupling graph $\mathcal{J}$. 

\begin{algorithm}[t]
\caption{Incremental Unbiased Markov Chain for XXZ Trace Estimation}
\label{alg:xxz_incremental}
\begin{algorithmic}[1]
\Require State $x \in \{0,1\}^n$, Coupling $\mathcal{J}$, Anisotropy $\Delta$, Halting prob $p_{\text{halt}}$
\Ensure Walk sequence $\mathcal{W} = \{(x_k, \mathbf{P}_k, \mathbf{W}_k)\}_{k=0}^L$

\State \textbf{Initialization:}
\State $\sigma_i \gets 1 - 2x_i$ \Comment{Map bits to physical spins $\sigma \in \{-1, 1\}^n$}
\State $L_i \gets \sum_{j \neq i} \mathcal{J}_{ij} \sigma_j$ \Comment{Initial local field vector $L \in \mathbb{R}^n$}
\State $E \gets \Delta \sum_{i<j} \mathcal{J}_{ij} \sigma_i \sigma_j$ \Comment{Initial diagonal energy in $O(n^2)$}
\State $\mathcal{W} \gets \emptyset$

\While{True}
    \State \textbf{1. Generate $U(1)$-Preserving Transitions:}
    \State $\mathcal{N} \gets \emptyset, \mathcal{W}_{off} \gets \emptyset$
    \ForAll{pairs $(i, j)$ such that $x_i=0, x_j=1$} \label{step:conservation}
        \State \Comment{\textbf{Conservation Law:} Only swap opposite spins to stay in sector $\Omega_m$}
        \State $x' \gets x \oplus (2^i + 2^j)$ \Comment{Generate bitwise swap neighbor}
        \State $\mathcal{N} \gets \mathcal{N} \cup \{x'\}$, \quad $\mathcal{W}_{off} \gets \mathcal{W}_{off} \cup \{2 \mathcal{J}_{ij}\}$
    \EndFor
    
    \State \textbf{2. Markov Transition Kernel Calculation:}
    \State $\mathcal{X}_{cand} \gets \{x\} \cup \mathcal{N}$, \quad $\mathbf{W} \gets [E] \cup \mathcal{W}_{off}$
    \State $\mathbf{P} \gets |\mathbf{W}| / \sum |\mathbf{W}|$ \Comment{Construct unbiased transition probabilities}
    \State $\mathcal{W} \gets \mathcal{W} \cup \{(x, \mathcal{X}_{cand}, \mathbf{W}, \mathbf{P})\}$
    
    \State \textbf{3. Termination Check:}
    \If{$\text{Uniform}(0,1) < p_{\text{halt}}$} \State \textbf{break} \EndIf
    
    \State \textbf{4. State Update and Incremental Local Field Maintenance:}
    \State $x_{next} \gets \text{Sample from } \mathcal{X}_{cand} \text{ via } \mathbf{P}$
    \If{$x_{next} \neq x$}
        \State $\mathcal{F} \gets \{i, j\}$ \Comment{Identify the two flipped indices}
        \For{$b \in \mathcal{F}$} \label{step:incremental_start}
            \State \Comment{\textbf{Local Field Maintenance:} Update energy in $O(d)$ time}
            \State $E \gets E - (\Delta \cdot \sigma_b \cdot L_b)$ \Comment{Subtract old interaction energy}
            \State $\sigma_b \gets -\sigma_b$ \Comment{Flip spin at site $b$}
            \ForAll{$k \in \text{Adj}(b)$} 
                \State $L_k \gets L_k + 2 \sigma_b \mathcal{J}_{bk}$ \Comment{Propagate change to neighbor fields}
            \EndFor
            \State $E \gets E + (\Delta \cdot \sigma_b \cdot L_b)$ \Comment{Add new interaction energy}
        \EndFor \label{step:incremental_end}
        \State $x \gets x_{next}$
    \EndIf
\EndWhile\\
\Return $\mathcal{W}$
\end{algorithmic}
\end{algorithm}

We would briefly like to mention that there is an initialization cost of $O(n^2)$. In this phase we pre-compute the local fields $L_i$ and energy $E$ for a single configuration after which every transition is performed in time $O(d)$. Finally if $J$ is structured (e.g., nearest-neighbor on a lattice) then $d$ is constant (e.g., $d=4$ for a 2D square lattice), making each step $O(1)$ independent of the size of the system.

\section{Experimental Details and Hyperparameters}

All evaluations were executed on a single workstation equipped with an AMD Ryzen 5 8-core processor and 32 GB of RAM, utilizing strictly CPU-based computations without hardware accelerators. 

To systematically evaluate the statistical stability and variance scaling of the HWE estimator across varying system sizes ($n \in \{6, 8, 10, 12\}$), we analyzed its performance across a grid of Monte Carlo hyperparameters. Unless otherwise specified in the ablation studies, the hyperparameter sweeps were bounded within the following ranges:
\begin{itemize}
    \item \textbf{Number of Random Walks ($R$):} $\{100, 200, 500, 1000\}$
    \item \textbf{Hutchinson Samples ($S$):} $\{50, 100, 200, 500\}$
    \item \textbf{Sampled Source Nodes ($M$):} $\{64, 128, 256, 512\}$
\end{itemize}
To ensure robust statistical significance, the mean relative errors and their corresponding standard errors (represented as shaded regions in all figures) were aggregated over 10 independent random sampling seeds for each configuration.

\section{Limitations}
\label{app:limitations}

The primary limitation of the HWE estimator stems from the fundamental \#P-hardness of computing quantum partition functions. While our approach strictly bounds memory and per-step time complexity to $\mathcal{O}(n+d)$, the sample complexity required to control the estimator's variance can scale exponentially with the system size $n$ in worst-case scenarios, such as near zero-temperature ($\beta \rightarrow \infty$) or in highly frustrated regimes. However, as demonstrated in our variance scaling experiment, this statistical noise can often be effectively suppressed in practice by scaling the trivially parallelizable Monte Carlo hyperparameters. 

Finally since HWE relies on importance weighting to traverse edges with negative weights, highly frustrated systems or near-zero temperatures $(\beta \to \infty)$ will induce paths with large alternating signs. Consequently, the variance of the estimator $\hat{\mathcal{Z}}$ will grow. Achieving an $\epsilon$-accurate estimate in these worst-case scenarios may require the number of walks $R$ and Hutchinson samples $S$ to scale exponentially with the system size $n$. However, as demonstrated empirically in Section 4, this variance can often be suppressed via trivial parallelization for practical system sizes.

\section{Broader Impacts}
This work introduces a foundational algorithmic improvement for the simulation of quantum spin Hamiltonians. By circumventing traditional explicit memory bottlenecks, it offers positive long-term impacts for computational research in quantum many-body physics, condensed matter, and materials science, potentially accelerating the in-silico discovery of novel materials. Given the strictly theoretical and mathematical nature of this algorithmic framework, we do not foresee any direct paths to negative societal impacts, malicious misuse, or privacy risks.